\documentclass[aps,prd,reprint,floatfix,amsmath,amssymb,nofootinbib]{revtex4-2}
\usepackage{graphicx,bm}
\usepackage{xcolor}
\definecolor{deepblue}{HTML}{155878}
\usepackage[colorlinks=true,linkcolor=deepblue,citecolor=deepblue,urlcolor=deepblue]{hyperref}
\hypersetup{pdftitle={Protecting a qutrit from leading Schwarzian backreaction in Jackiw-Teitelboim gravity},pdfauthor={Wen-Yu Wen}}
\newcommand{\id}{\mathbf{1}}
\newcommand{\ee}{\varepsilon}
\newcommand{\av}[1]{\langle #1\rangle}
\newcommand{\ket}[1]{\lvert #1\rangle}
\newcommand{\bra}[1]{\langle #1\rvert}
\newcommand{\Tr}{\operatorname{Tr}}
\newcommand{\ran}{\operatorname{ran}}
\newcommand{\sech}{\operatorname{sech}}

\newcommand{\rank}{\operatorname{rank}}

\newcommand{\scal}{k_{\mathrm{sc}}}
\newcommand{\N}{\mathcal N}

\newcommand{\Dmax}{D_E^{\max}}
\newcommand{\tw}{\mathrm{T}}
\newcommand{\AIplot}{OpenAI Codex assisted with the plotting code.}
\begin{document}
\lefthyphenmin=2 \righthyphenmin=3
\title{Protecting a qutrit from leading Schwarzian backreaction\texorpdfstring{\\}{} in Jackiw--Teitelboim gravity}
\author{Wen-Yu Wen}
\email{wenw@cycu.edu.tw}
\affiliation{Department of Physics and Center for High Energy Physics, Chung Yuan Christian University, Taoyuan, Taiwan}

\begin{abstract}
A qubit that controls a boundary pulse in Jackiw--Teitelboim gravity can detect relative phases in a matter state. We show how to protect a three-level state, or qutrit, from this effect. We construct four scalar wave packets with the same thermal response. At the thermal saddle, their overlap with the pulse vanishes, as do its first derivatives with respect to temperature and pulse delay. Two weighted integrals of each packet determine how the leading Schwarzian response depends on the input. Omitting one linear combination of the four packets makes this response identical for all qutrit states. We verify the cancellation using ordered four-point functions for operators of scaling dimensions one and three halves. After discarding the control, we optimize recovery on both boundaries. At fixed temperature and finite nonzero pulse strength, the worst-case entanglement infidelity is quadratic in the inverse Schwarzian coupling for the four levels and at most fourth order for the qutrit. Changing the pulse shape can remove this protection.
\end{abstract}
\maketitle

\section{Introduction}\label{sec:intro}
Consider two matter states with the same populations but opposite relative phases. A qubit controls whether a pulse acts on the right boundary of a two-sided gravitational system. If the qubit records the relative phase, discarding it can destroy coherence between the two states. Which superpositions can we recover when gravity couples the matter to the control?

In the theory of Jackiw--Teitelboim (JT) gravity~\cite{Teitelboim,Jackiw}, matter changes the relation between boundary proper time and the bulk time coordinate. We call this relation the boundary clock. On the thermal disk the Schwarzian action governs its fluctuations. Exchange of a clock fluctuation gives a connected contribution to the matter four-point function~\cite{MSY,EMV}. Changing the order of two operators isolates the causal response of the clock~\cite{HW,LMTV}. We use this response to compute the difference between two measurement probabilities on the control qubit.

\begin{figure*}[t]
\centering
\includegraphics[width=0.99\textwidth]{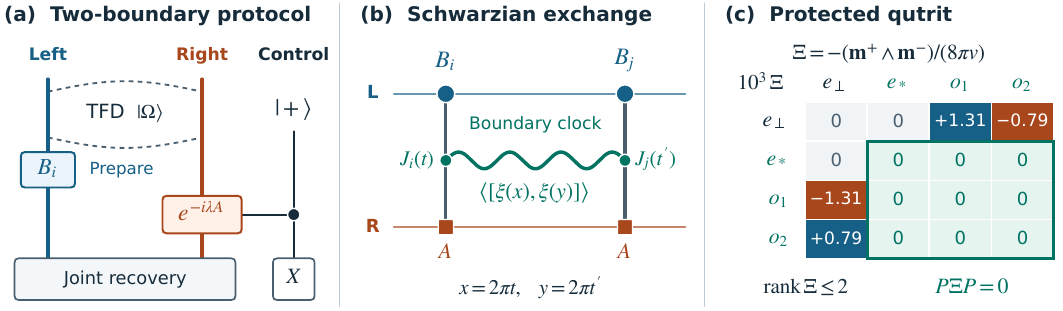}
\caption{How the boundary pulse probes a matter state. (a) An insertion \(B_i\) on the left prepares a state from the thermofield double (TFD) \(\ket{\Omega}\). A qubit controls the pulse on the right. We measure \(X\) on the qubit to diagnose leakage. In the recovery experiment we discard the qubit and use both boundaries. (b) Each left insertion contracts with one right insertion. The wavy line represents the clock response that connects the two contractions. (c) For a scalar of dimension one, a rotation puts every nonzero entry of the leading response \(\Xi\) in the row or column of \(e_\perp\). Omitting \(e_\perp\) leaves the outlined zero block. Values of \(10^3\Xi\) are rounded. \AIplot}
\label{fig:protocol}
\end{figure*}

The experiment is shown in Fig.~\ref{fig:protocol}. We prepare four states with wave packets on the left boundary and choose a pulse on the right. At the thermal saddle the control gives the same signal for every superposition of the four states. We also match the response to a small temperature change and remove the first-order effect of a delay in the pulse. These conditions let us isolate the effect of gravitational backreaction.

The leading phase signal depends on two real moments of each wave packet. The resulting response matrix has rank at most two. In our examples it has two independent null vectors. We can keep a third state because it couples only to the fourth state, which we omit. The three remaining states encode a qutrit. The zero block in Fig.~\ref{fig:protocol}(c) shows why this works for arbitrary complex superpositions.

Quantum error correction in gravity has been used to study bulk reconstruction~\cite{ADH}, the loss of microscopic degrees of freedom in the Sachdev--Ye--Kitaev model~\cite{CL,BNS}, and errors on a bath coupled to a gravitating region~\cite{BKLP}. In the present setting only the control qubit is lost. The decoder may act jointly on the two boundaries. For this error model the correction conditions~\cite{KL,Beny} reduce to a test on a single matrix of boundary correlators~\cite{CKZ,Compression}.

We calculate that matrix in Secs.~\ref{sec:channel} and \ref{sec:rank}. Section~\ref{sec:recovery} relates its spectrum to the recovery error. We construct and test the qutrit in Sec.~\ref{sec:packets}. Section~\ref{sec:many} explains why the same encoding works at different pulse strengths and how a change in pulse shape can expose the stored phase.

\section{States and boundary pulse}\label{sec:channel}
\subsection{Preparing the matter states}
We work on the thermal disk at inverse temperature \(\beta\). The Schwarzian coupling is \(C\), and the expansion parameter is \(\gamma=\beta/C\ll1\). We set \(\hbar=k_{\rm B}=1\) and measure the times \(t,s\) in units of \(\beta\). To study the temperature dependence, we change the inverse temperature to \(r\beta\) while keeping the physical wave packets and the time unit fixed.

The matter field is a free scalar. Its Hermitian boundary operator \(O\) has scaling dimension \(\Delta>0\) and unit vacuum two-point coefficient. We absorb \(\beta^\Delta\) into \(O\). At fixed geometry its correlators obey Wick's rule. The two boundaries are separated by half a thermal circle. With our time convention, the two-point function across the boundaries at the saddle is
\begin{equation}
 L_\Delta(t,s;r)=
 \left[\frac{\pi}{r\cosh[\pi(t-s)/r]}\right]^{2\Delta}.
 \label{eq:L}
\end{equation}
We omit the argument \(r\) at \(r=1\). Reversing the time coordinate on either boundary also reverses the corresponding pulse profiles.

Let \(\ket{\Omega}\) be a regulated two-sided thermal state~\cite{TFD,PW}. The left and right operator algebras commute. We smear the left operator with \(d\) real profiles \(b_i\) and the right operator with one real profile \(a\). We assume that the profiles are smooth and decay fast enough for the integrals below to converge. Define
\begin{gather}
 B_i=\int dt\,b_i(t) O_L(t),\quad
 A=\int ds\,a(s) O_R(s), \label{eq:ops}\\
 W\ket{i}=B_i\ket{\Omega},\quad
 G_\gamma=W^\dagger W,\quad V=W G_\gamma^{-1/2}.
 \label{eq:V}
\end{gather}
The columns of \(W\) are the prepared states. Their Gram matrix \(G_\gamma\) includes gravitational corrections. We assume it is invertible. Multiplication by \(G_\gamma^{-1/2}\) gives orthonormal states at each \(C\). When we hold an encoding fixed, we hold its coefficients fixed in this normalized basis. We need no tensor product decomposition of the gravitational Hilbert space.

An insertion \(B_i\) can be nonunitary. We compare different preparations of the joint state. A trace-preserving operation on the left with Kraus operators \(L_\alpha\) would leave every right observable \(R\) unchanged, since \(\sum_\alpha L_\alpha^\dagger R L_\alpha=R\). The phase measurement below is consistent with this absence of signaling.

\subsection{Matching the wave packets}
At the thermal saddle define the Gram matrix \(G_{ij}(r)=\av{B_iB_j}_{0,r}\), the pulse variance \(v(r)=\av{A^2}_{0,r}\), and the overlap \(w_i(r,\eta)=\av{B_i A_\eta}_{0,r}\). The delayed pulse \(A_\eta\) uses \(O_R(s+\eta/2\pi)\) in Eq.~\eqref{eq:ops}. We require \(v=v(1)>0\). At \(r=1\) and \(\eta=0\) we impose
\begin{align}
 G&=\id,\qquad H\equiv-\partial_rG=q\id,\label{eq:GH}\\
 w_i&=\partial_r w_i=\partial_\eta w_i=0
 \quad (1\leq i\leq d).\label{eq:w}
\end{align}
Equation~\eqref{eq:GH} makes the packets orthonormal and gives every normalized superposition the same thermal slope \(q\). It constrains both the real and imaginary parts of the Gram matrix. Equation~\eqref{eq:w} removes the direct overlap with the pulse and its linear response to changes in temperature and timing. We call such packets \emph{matched}. Appendix~\ref{app:cal} constructs two examples. The rank bound below assumes that such packets exist.

\subsection{Measuring the information in the control}
We initialize the control in \(\ket{+}=(\ket0+\ket1)/\sqrt2\). The system evolves by the identity on branch 0 and by \(U_\lambda=\exp(-i\lambda A)\) on branch 1. We use the exponential of one smeared operator. A time-ordered drive of local fields would generally give a different unitary at finite strength. After we discard the control, the channel acting on an input density matrix \(\rho\) is
\begin{equation}
 \N(\rho)=\tfrac12(V\rho V^\dagger+
 U_\lambda V\rho V^\dagger U_\lambda^\dagger).
 \label{eq:N}
\end{equation}

The two branches overlap through the matrix \(K=V^\dagger U_\lambda V\). The thermal state is even under \(O\mapsto-O\), and every column of \(V\) is odd. Hence \(V^\dagger\sin(\lambda A)V=0\) and \(K\) is Hermitian. Tracing out the system instead gives the state \(\N^c(\rho)\) of the control,
\begin{align}
 K&=V^\dagger U_\lambda V=V^\dagger\cos(\lambda A)V,\label{eq:defK}\\
 \N^c(\rho)&=\tfrac12[\id+\Tr(\rho K)X],\label{eq:complement}
\end{align}
where \(X\) is the Pauli operator. Measuring \(X\) therefore captures all dependence of the control on the input.

An isometry \(S\) selects an \(m\)-dimensional code within the \(d\) levels. Write \(P=SS^\dagger\) for its projector and \(K_P=S^\dagger K S\) for the matrix of overlaps within the code. We call \(K_P\) the compression of \(K\). The two diagonal error products are proportional to the identity. The Knill--Laflamme conditions~\cite{KL} therefore give exact recovery precisely when \(K_P\) is a multiple of the identity.

We measure leakage by the largest trace distance between the control states for any two code inputs. By Eq.~\eqref{eq:complement} this distance is half the largest difference in \(X\) polarization. The two extreme eigenstates of \(K_P\) attain it, so
\begin{equation}
 \Dmax(P)=\frac{\lambda_{\max}(K_P)-\lambda_{\min}(K_P)}{2}.
 \label{eq:leak}
\end{equation}
For a direct test of relative phase, take \(\ket{\psi_\pm}=(\ket i\pm i\ket j)/\sqrt{2}\) with \(i\ne j\). These states have equal populations. The difference in the probabilities of obtaining \(X=+1\) is
\begin{equation}
 D_{ij}=\Pr(+X|\psi_+)-\Pr(+X|\psi_-)=-\Im K_{ij}.
 \label{eq:readout}
\end{equation}
This measurement isolates one imaginary matrix element. A test of correctability must also include the real part of \(K_P\).

The natural measure of pulse strength is \(\ee=\lambda^2v\). At the saddle, Wick's rule gives
\begin{equation}
 W^\dagger U_\lambda W=e^{-\ee/2}(G-\lambda^2ww^\dagger).
 \label{eq:saddle}
\end{equation}
Since \(w=0\), normalization gives \(K=e^{-\ee/2}\id\). Thus the control can respond to the pulse even though it cannot distinguish any two logical inputs. We now calculate how fluctuations of the boundary clock change this conclusion.

\section{Schwarzian backreaction}\label{sec:rank}
At fixed finite \(\ee\), two real moments \(m_i^\pm\) of each packet \(b_i\) determine the first input-dependent correction to the overlap. We find
\begin{align}
 K&=\scal\id-i\gamma f(\ee)\Xi+O(\gamma^2),
 \quad f(\ee)=\ee e^{-\ee/2},\label{eq:K}\\
 \Xi&=-\frac{\bm m^+\wedge\bm m^-}{8\pi v},\label{eq:Xi}\\
 m_i^\pm&=\Delta\int dt\,ds\, b_i(t)a(s)L_\Delta(t,s)
 \frac{e^{\pm\pi(t+s)}}{\cosh[\pi(t-s)]} .\label{eq:m}
\end{align}
Here \(\scal=\Tr K/d=e^{-\ee/2}+O(\gamma)\), and \((u\wedge w)_{ij}=u_iw_j-w_iu_j\). The sign follows from the order of the two probabilities in Eq.~\eqref{eq:readout}.

Equation~\eqref{eq:Xi} confines the range of \(\Xi\) to the span of \(\bm m^+\) and \(\bm m^-\), whatever the number of packets. To see why only these two moments survive, we first calculate the response to a weak pulse. We then sum the terms needed at finite pulse strength.

\subsection{The boundary clock}
The boundary time \(F\) increases monotonically and obeys \(F(\tau+\beta)=F(\tau)+\beta\). Its Euclidean action is
\begin{align}
 I[F]&=-C\int_0^\beta d\tau\,
 \{\tan[\pi F(\tau)/\beta],\tau\},\nonumber\\
 \{Y,\tau\}&=Y'''/Y'-\tfrac32(Y''/Y')^2 .
 \label{eq:action}
\end{align}
Fractional linear transformations of \(\tan(\pi F/\beta)\) describe the same configuration. Set \(u=2\pi\tau/\beta\) and \(2\pi F/\beta=u+\epsilon(u)\). Expanding about \(F=\tau\) and integrating by parts gives~\cite{MSY}
\begin{equation}
 I_2=\frac{\pi}{\gamma}\int_0^{2\pi} du\,
 [(\epsilon'')^2-(\epsilon')^2].
 \label{eq:I2}
\end{equation}
We remove the redundant Fourier modes \(0,\pm1\). Continuing the propagator to Lorentzian angular time \(x\) gives the commutator of the clock displacement \(\xi\) (Appendix~\ref{app:kernel}),
\begin{align}
 \av{[\xi(x),\xi(y)]}
 &=\frac{i\gamma}{2\pi}h(x-y)+O(\gamma^2),\nonumber\\
 h(x)&=\sinh x-x .
 \label{eq:comm}
\end{align}
The same function governs the classical response to a source. For \(h(x)=\sinh x-x\), the first three initial values \(h(0),h'(0),h''(0)\) vanish and \(h'''(0)=1\). Thus \(\Theta(x)h(x)\) is the retarded Green function of \(\partial_x^4-\partial_x^2\). Subtracting the advanced Green function gives \(h(x)\)~\cite{HW}. The clock displacement depends on the choice of gauge. In the calculation below it enters through the difference between two orderings of a gauge-invariant matter correlator.

\subsection{What the weak pulse measures}
To separate the information about the input from the response common to all states, define
\begin{equation}
 Q^c_{ij}=\av{B_i B_j A^2}_\gamma
             -(G_\gamma)_{ij}\av{A^2}_\gamma .
 \label{eq:Qc}
\end{equation}
The subscript \(\gamma\) includes gravitational corrections. Expanding the cosine in Eq.~\eqref{eq:defK} and normalizing the states gives
\begin{align}
 K={}&\left(1-\tfrac12\lambda^2\av{A^2}_\gamma\right)\id \nonumber\\
 &-\tfrac12\lambda^2 G_\gamma^{-1/2}Q^cG_\gamma^{-1/2}
 +O(\lambda^4).
 \label{eq:weak}
\end{align}
Since \(w=0\) at the saddle, \(Q^c\) starts at order \(\gamma\). We can set \(G_\gamma^{-1/2}=\id\) in this term at first order. A change in the Gram matrix alone therefore produces no phase signal. For \(i\ne j\), Eq.~\eqref{eq:readout} becomes
\begin{equation}
 D_{ij}=\frac{\lambda^2}{4i}
  \av{[B_i,B_j]A^2}_{c}
 +O(\gamma^2\lambda^2+\gamma\lambda^4),
 \label{eq:weakD}
\end{equation}
where \(\av{[B_i,B_j]A^2}_c=Q^c_{ij}-Q^c_{ji}\).

\subsection{Terms removed by matching}
There are three ways to pair the four insertions in \(\av{B_iB_jA^2}\). The first pairs the left insertions with each other and the right insertions with each other. Its leading connected contribution is the thermal covariance~\cite{MSY}
\begin{equation}
 Q^{\rm same}_{ij}=
 \frac{(\partial_r G_{ij})(\partial_r v)}
      {\partial_r^2\log Z_{\rm cl}}\bigg|_1,
 \quad
 \partial_r^2\log Z_{\rm cl}\big|_1=\frac{4\pi^2}{\gamma}.
 \label{eq:thermal}
\end{equation}
Here \(Z_{\rm cl}=Z_{\rm cl}(r\beta)\). By Eq.~\eqref{eq:GH}, \(\partial_r G=-q\id\) at \(r=1\), so this contribution is the same for all inputs. Matching the imaginary part of the slope is necessary when the commutator on a single boundary depends on temperature.

In the two other pairings each left insertion contracts with a right insertion. For one such pair define \(z=2\pi(t-s)\), \(p(z)=-2+z\tanh(z/2)\), and \(u(z)=\tanh(z/2)\). Use \(z'\) for the second pair. After factoring out the two saddle correlators and \(\gamma\Delta^2/(4\pi^2)\), both orderings have the same real kernel,
\begin{equation}
 p(z)p(z')+\pi^2 u(z)u(z').
 \label{eq:real}
\end{equation}
Appendix~\ref{app:kernel} gives the complete kernels. The factors in Eq.~\eqref{eq:real} have a direct interpretation. At the calibration point,
\begin{align}
 \partial_r L_\Delta(t,s;r)\big|_1&=\Delta p(z)L_\Delta(t,s),\nonumber\\
 \left.\partial_\eta L_\Delta(t,s+\eta/2\pi)\right|_0
 &=\Delta u(z)L_\Delta(t,s).
 \label{eq:derivs}
\end{align}
After integration each term in Eq.~\eqref{eq:real} is a product of derivatives of \(w_i\) and \(w_j\). Both vanish by Eq.~\eqref{eq:w}. The imaginary part of the nested pairing also consists of products of these derivatives and vanishes for the same reason. This leaves only the imaginary part of the crossed pairing.

\subsection{The phase signal}
To evaluate the commutator in Eq.~\eqref{eq:weakD}, exchange the two left insertions. The two right insertions have the same profile, so their time integrals are symmetric. The propagators between opposite boundaries remain on the same analytic branch because the boundaries are half a thermal circle apart. Only the propagator between the left endpoints changes branch.

Under the shift \(t\mapsto t+\xi(2\pi t)/(2\pi)\), a primary varies by
\begin{equation}
 \delta O_L(t)=\Delta\xi'(2\pi t)O_L(t)
 +\frac{\xi(2\pi t)}{2\pi}\partial_t O_L(t).
 \label{eq:primary}
\end{equation}
The prime on \(\xi\) denotes an angular derivative. Contracting with the right pulse and integrating the first term by parts gives the source \(J_i\) for the clock,
\begin{align}
 \ell_a(t)&=\int ds\,a(s)L_\Delta(t,s),\nonumber\\
 J_i(t)&=\frac{-\Delta b_i'(t)\ell_a(t)
                +(1-\Delta)b_i(t)\ell_a'(t)}{2\pi}.
 \label{eq:source}
\end{align}
The term proportional to \(\ell_a'\) vanishes for \(\Delta=1\) and must be kept for other dimensions. The two ways of assigning the right insertions to the left endpoints give equal contributions. Their sum is
\begin{align}
 \av{[B_i,B_j]A^2}_c
 &=2\int dt\,dt'\,J_i(t)J_j(t')\nonumber\\
 &\hspace{12mm}\times\av{[\xi(2\pi t),\xi(2\pi t')]}+O(\gamma^2).
 \label{eq:pair}
\end{align}
Substitution into Eq.~\eqref{eq:weakD} gives \(D_{ij}=\gamma\ee\Xi_{ij}+O(\gamma^2\ee+\gamma\ee^2)\), with
\begin{equation}
 \Xi_{ij}=\frac{1}{4\pi v}\int dt\,dt'\,J_i(t)J_j(t')
 h(2\pi(t-t')) .
 \label{eq:causal}
\end{equation}
Thus we can compute the difference between two quantum probabilities by solving a classical equation with sources fixed by the matter correlators.

The distinction between a prescribed clock and a clock that responds to matter is particularly clear for \(\Delta=1\). For a prescribed monotone change of time, the smeared field commutator is proportional to \(i\int b_i b_j'\,dt\). A change of integration variable leaves this integral invariant. It vanishes by Eq.~\eqref{eq:GH}. Averaging over prescribed clock histories would still give zero. The signal in Eq.~\eqref{eq:pair} arises because the matter sources perturb the clock.

\subsection{Why two moments suffice}
Write \(Z_i=\int dt\,J_i(t)\), \(T_i=\int dt\,2\pi t J_i(t)\), and \(M_i^\pm=\int dt\, e^{\pm 2\pi t}J_i(t)\). Separating the exponential and linear parts of \(h\) in Eq.~\eqref{eq:causal} gives
\begin{equation}
 4\pi v\,\Xi=\tfrac12 M^+\wedge M^- -T\wedge Z .
 \label{eq:wedge}
\end{equation}
The time delay condition removes the linear part. Indeed, integrating Eq.~\eqref{eq:source} gives
\begin{equation}
 Z_i=\frac{1}{2\pi}\int dt\,b_i(t)\ell_a'(t)
 =-\partial_\eta w_i=0 .
 \label{eq:zero}
\end{equation}
For the two exponential terms, use \(\partial_t L_\Delta=-2\pi\Delta u(z)L_\Delta\) and integrate the derivative of \(b_i\) by parts. This yields
\begin{align}
 M_i^\pm&=\Delta\int dt\,ds\, b_i(t)a(s)L_\Delta(t,s)
 \nonumber\\[-2pt]
 &\hspace{13mm}\times e^{\pm2\pi t}[\pm1-u(z)] =\pm m_i^\pm.
 \label{eq:boost}
\end{align}
The final equality follows from \(1\mp\tanh y=e^{\mp y}/\cosh y\). Equations~\eqref{eq:wedge}--\eqref{eq:boost} give Eq.~\eqref{eq:Xi}. The clock fixes the two exponentials. The scaling dimension and the pulse shape determine how each packet weights them. Without the delay condition, both \(T\wedge Z\) and the real response proportional to \(u(z)u(z')\) can survive.

\subsection{Finite pulse strength}
We now keep all powers of \(\lambda\) at first order in \(\gamma\). In a term containing \(A^{2n}\), the state-dependent exchange must connect the two left--right contractions. If it connects only one of them to a right--right pair, the other left--right contraction gives \(w_i\) or \(w_j\), which vanishes. Corrections confined to the right boundary are independent of the input. Equation~\eqref{eq:thermal} accounts for the case in which the two left insertions contract with each other.

There are \(\binom{2n}{2}\) ways to choose the two right insertions that couple to the left and \((2n-3)!!\) ways to pair the rest. Equation~\eqref{eq:pair} already includes both assignments of the chosen insertions. Relative to the \(A^2\) term, the cosine series therefore gives
\begin{equation}
 \sum_{n\ge1}
 \frac{2(-1)^{n-1}}{(2n)!}\binom{2n}{2}(2n-3)!!\,
 \ee^{n-1}=e^{-\ee/2}.
 \label{eq:resum}
\end{equation}
Here \((-1)!!=1\). Multiplying the weak-pulse result by this factor gives \(f(\ee)=\ee e^{-\ee/2}\) in Eq.~\eqref{eq:K}. The strength changes the magnitude of the signal while leaving the two moment vectors fixed. This calculation sums the pulse expansion only at first order in \(\gamma\). We hold the profiles, durations, and time separations fixed in thermal units as \(\gamma\to0\). The result does not cover separations that grow with the scrambling time.

\section{Encoding and recovery}\label{sec:recovery}
\subsection{Why three levels can be protected}
Suppose the two moments are linearly independent. The real range of \(\Xi\) is the plane \(\mathcal L=\operatorname{span}_{\mathbb R}\{\bm m^+,\bm m^-\}\). Choose any real unit vector \(n\) in this plane and omit it from the encoding. The projector onto the remaining states is
\begin{equation}
 P=\id-nn^\tw .
 \label{eq:P}
\end{equation}
Both projected moment vectors now lie on the same line. Their antisymmetric product vanishes. It follows that
\begin{equation}
 P\Xi P=0,\qquad PKP=\scal P+O(\gamma^2).
 \label{eq:hyper}
\end{equation}

For four levels, \(\ker\Xi\) contains only two independent states. The third state is the direction in \(\mathcal L\) perpendicular to \(n\). The action of \(\Xi\) sends this state along \(n\), so a second projection removes its response. The condition for protection is \(P\Xi P=0\). Requiring \(\Xi P=0\) would discard one state unnecessarily.

The same argument gives a complex code of dimension \(d-1\) for \(d\) matched levels. At any fixed \(0<\ee<\infty\), the full space still leaks information at first order if \(\Xi\ne0\). The dimension \(d-1\) is then maximal. If the moments are linearly dependent, \(\Xi=0\) and all \(d\) levels are protected to this order.

\subsection{Recovery on the two boundaries}
To quantify the protection, let \(\mathcal R\) be a trace-preserving decoder acting jointly on the boundaries after we discard the control. The encoded channel is \(\N_P(\rho)=\N(S\rho S^\dagger)\). Entanglement fidelity is the probability that the recovered state and a reference pass a projection onto their initial purification~\cite{Schumacher}. If the recovered channel has Kraus operators \(A_\ell\), then
\begin{equation}
 F_e(\rho,\mathcal R\N_P)=\sum_\ell|\Tr(\rho A_\ell)|^2 .
 \label{eq:input}
\end{equation}
We use two criteria. \(F_{\rm mix}\) is the optimal fidelity for the maximally mixed state \(\id_m/m\). For \(F_{\rm wc}\) we choose a decoder, minimize its fidelity over all inputs, and maximize that minimum over decoders. We now show that the same decoder attains both optima.

Set \(V_P=VS\). Taking the normalized sum and difference of the two Kraus maps in Eq.~\eqref{eq:N} gives
\begin{align}
 F_s&=\tfrac12(\id+sU_\lambda)V_P,\qquad s=\pm1,\nonumber\\
 F_s^\dagger F_s&=\tfrac12(\id_m+sK_P),\qquad F_+^\dagger F_-=0.
 \label{eq:branches}
\end{align}
Hermiticity of \(K_P\) gives \(F_+^\dagger F_-=0\), so the two output spaces are orthogonal. A measurement on the boundaries can distinguish them. Write \(F_s=W_s\sqrt{F_s^\dagger F_s}\). Once the measurement identifies the space \(s\), apply \(W_s^\dagger\). The resulting logical Kraus operators are
\begin{equation}
 A_s=\sqrt{(\id_m+sK_P)/2}.
 \label{eq:decoder}
\end{equation}
This construction implements transpose recovery for orthogonal error spaces~\cite{Zheng,Li}. If a branch is singular, we use the polar isometry only on its support. We may complete the decoder arbitrarily on the unused output space to preserve the trace.

Let \(\kappa_j\) denote the eigenvalues of \(K_P\), with smallest and largest values \(\kappa_-\) and \(\kappa_+\). In this eigenbasis \(A_+\) and \(A_-\) are diagonal. Their two entries for state \(j\) form a unit vector,
\begin{equation}
 t_j=\tfrac12\arccos\kappa_j,\qquad
 z_j=(\cos t_j,\sin t_j).
 \label{eq:z}
\end{equation}
With \(p_j=\bra j\rho\ket j\), Eq.~\eqref{eq:input} becomes
\begin{equation}
 F_e=\left\|\sum_j p_j z_j\right\|^2.
 \label{eq:arc}
\end{equation}
The maximally mixed state gives equal weights. The worst input gives the shortest weighted sum. The vectors lie on an arc of angle \(\Delta t=\max_j t_j-\min_j t_j\). Each has projection at least \(\cos(\Delta t/2)\) along the bisector. Equal weights on the endpoints attain that bound. Thus
\begin{align}
 F_{\rm mix}(P)&=\frac{1}{m^2}\sum_{s=\pm1}
 \left(\sum_j\sqrt{\frac{1+s\kappa_j}{2}}\right)^2,\label{eq:fe}\\
 F_{\rm wc}(P)&=\cos^2\!\left(
 \frac{\arccos\kappa_- -\arccos\kappa_+}{4}\right).
 \label{eq:wc}
\end{align}

To show that no other decoder improves either result, take any decoder with Kraus maps \(R_\ell\) and an input diagonal in the eigenbasis of \(K_P\). For each \(s\), the triangle inequality and trace preservation give
\begin{align}
 \left(\sum_\ell|\Tr(\rho R_\ell F_s)|^2\right)^{1/2}
 &\leq\sum_j p_j\left(\sum_\ell
 |\bra j R_\ell F_s\ket j|^2\right)^{1/2}\nonumber\\
 &\leq\sum_jp_j\sqrt{(1+s\kappa_j)/2}.
 \label{eq:upper}
\end{align}
The decoder in Eq.~\eqref{eq:decoder} reaches this bound for both signs. Choosing the uniform input proves optimality for \(F_{\rm mix}\). Choosing the equal mixture of the two extreme eigenstates bounds the minimum fidelity of every decoder from above. Our decoder attains that value in its worst case by Eq.~\eqref{eq:arc}.

\subsection{From leakage to recovery error}\label{sec:scaling}
The two fidelities measure different features of the spectrum. Let \(\bar\kappa=\Tr K_P/m\) and \(\delta_k=\max_j|\kappa_j-\bar\kappa|\). For a narrow spectrum with the mean away from \(\pm1\), expanding Eqs.~\eqref{eq:fe} and \eqref{eq:wc} gives
\begin{align}
 1-F_{\rm mix}&=\frac{\sum_j(\kappa_j-\bar\kappa)^2}
 {4m(1-\bar\kappa^2)}+O(\delta_k^3),\label{eq:var}\\
 1-F_{\rm wc}&=\frac{[\Dmax(P)]^2}
 {4(1-\bar\kappa^2)}+O(\delta_k^3).
 \label{eq:wcvar}
\end{align}
The mixed-input error depends on the variance of the eigenvalues. The worst-case error depends on the square of their range.

Set \(\sigma=\|\Xi\|_2\), where \(\|\cdot\|_2\) is the spectral norm. The two nonzero eigenvalues of \(-i\Xi\) are \(\pm\sigma\). At fixed \(0<\ee<\infty\), \(1-\bar\kappa^2=1-e^{-\ee}+O(\gamma)\) stays positive for sufficiently small \(\gamma\). On the full space the two first-order shifts give
\begin{equation}
 \begin{pmatrix}1-F_{\rm mix}\\1-F_{\rm wc}\end{pmatrix}
 =\frac{\gamma^2 f(\ee)^2\sigma^2}{4(1-e^{-\ee})}
 \begin{pmatrix}2/d\\1\end{pmatrix}+O(\gamma^3).
 \label{eq:parent}
\end{equation}
For the fixed encoding in Eq.~\eqref{eq:P}, the spread of the compressed eigenvalues is only \(O(\gamma^2)\). Hence
\begin{equation}
 0\leq 1-F_{\rm mix}(P)\leq 1-F_{\rm wc}(P)=O(\gamma^4).
 \label{eq:fourth}
\end{equation}
In particular, for \(d=4\) the infidelity is quadratic in \(\beta/C\) on the full space and at most fourth order on the qutrit. A nonzero fourth-order coefficient would require a second-order splitting of the overlap. We have calculated only the first-order response. At zero pulse strength the channel is exactly reversible. The expansion in the spectral spread is not uniform as the mean approaches either endpoint.

\begin{figure*}[t]
\centering
\includegraphics[width=.97\textwidth]{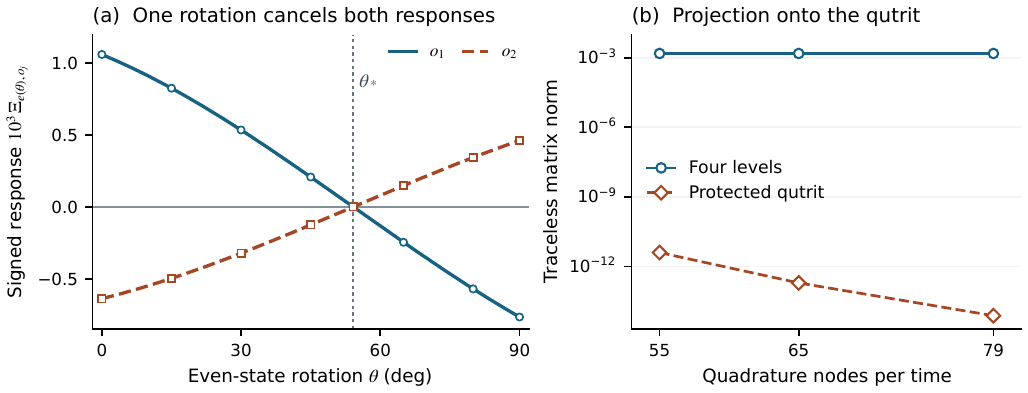}
\caption{Testing the encoding for \(\Delta=1\). (a) The curves show the two signed responses calculated from Eq.~\eqref{eq:m}. The points come from integrating the ordered four-point function. Both responses vanish at \(\theta_*=54.1453^\circ\). (b) The vertical axis gives the spectral norm of the traceless part of the mixed exchange divided by \(2v\gamma\). The four-level response converges to a nonzero value. The residual on the qutrit decreases as we refine the grid. Table~\ref{tab:check} lists the integration ranges. \AIplot}
\label{fig:angle}
\end{figure*}

\subsection{The best qutrit at finite coupling}\label{sec:finite}
The preceding encoding uses only the leading gravitational response. If the full matrix \(K\) is known, we can also optimize the choice of qutrit at each \(C\). Let \(k_1\leq k_2\leq k_3\leq k_4\) be its eigenvalues. The eigenvalues of any three-dimensional compression interlace them~\cite{CKZ},
\begin{equation}
 k_1\leq\kappa_1\leq k_2\leq\kappa_2\leq k_3\leq\kappa_3\leq k_4 .
 \label{eq:interlace}
\end{equation}
The spectral width is at least \(k_3-k_2\). Retain the two middle eigenstates and choose a superposition of the outer pair with expectation in \([k_2,k_3]\). This achieves the minimum width. Define \(\vartheta_j=\arccos k_j\) and \(h_*=(\vartheta_2-\vartheta_3)/4\). The optimal leakage and fidelities are
\begin{align}
 \min_{\rank P=3}\Dmax(P)&=(k_3-k_2)/2,\label{eq:exactD}\\
 \max_{\rank P=3}F_{\rm wc}(P)&=\cos^2h_* ,\label{eq:bestwc}\\
 \max_{\rank P=3}F_{\rm mix}(P)&=(1+2\cos h_*)^2/9.
 \label{eq:best}
\end{align}
The first two results follow from the two extreme eigenvalues of the compression. For the last, the sum of the extreme vectors in Eq.~\eqref{eq:z} has length at most \(2\cos h_*\). The third vector adds one to that length if it points along the bisector. This requires the expectation of \(K\) in the outer superposition to be \(k_*=\cos[(\vartheta_2+\vartheta_3)/2]\). When \(k_4>k_1\), assign probability \((k_*-k_1)/(k_4-k_1)\) to eigenstate 4. The same qutrit then attains all three optima. If \(k_1=k_4\), every qutrit works. In general an exactly correctable qutrit exists if and only if \(k_2=k_3\).

For \(k=(-0.80,-0.25,0.45,0.90)\), the optimal qutrit has leakage \(0.35\), worst-case fidelity \(0.9680\), and mixed-input fidelity \(0.9786\). Appendix~\ref{app:check} describes tests of these formulas on 128 finite-dimensional channels.

To identify the gravitational input needed at the next order, suppose that
\begin{equation}
 K=\scal\id-i\gamma f(\ee)\Xi+\gamma^2 B+O(\gamma^3),
 \label{eq:B}
\end{equation}
with \(\rank\Xi=2\). Let \(P_0\) project onto \(\ker\Xi\), and let \(g_2\) be the gap between the two eigenvalues of \(P_0BP_0\) on this kernel. Degenerate perturbation theory gives \(k_3-k_2=\gamma^2g_2+O(\gamma^3)\). Substituting this gap into Eqs.~\eqref{eq:bestwc} and \eqref{eq:best} gives
\begin{align}
 1-\max_{\rank P=3}F_{\rm wc}(P)
 &=\frac{\gamma^4g_2^2}{16(1-e^{-\ee})}+O(\gamma^5),\nonumber\\
 1-\max_{\rank P=3}F_{\rm mix}(P)
 &=\frac{\gamma^4g_2^2}{24(1-e^{-\ee})}+O(\gamma^5).
 \label{eq:next}
\end{align}
These coefficients apply when the qutrit can vary with \(C\). For a fixed encoding \(S\) satisfying Eq.~\eqref{eq:hyper}, the variance and spectral width of \(S^\dagger B S\) enter Eqs.~\eqref{eq:var} and \eqref{eq:wcvar}. Neither calculation fixes the value of \(B\). In the weak-pulse limit the exact Schwarzian four-point functions~\cite{MTV} could determine its term of order \(\lambda^2\). At finite pulse strength one must also include higher matter moments and the corrected Gram matrix.

\section{Constructing and testing the qutrit}\label{sec:packets}
\begin{table}[!btp]
\caption{Convergence of the ordered four-point integral at \(\Delta=1\). We use \(N\) equally spaced points in \([-b,b]\) for each time. The middle columns give the norms plotted in Fig.~\ref{fig:angle}(b). The ratio of the two singular values \(s_2\leq s_1\) of \(S_{eo}\) tests the prediction that this block has rank one.}
\label{tab:check}
\begin{ruledtabular}
\begin{tabular}{ccccc}
 \(N\)& \(b\)& Four levels & Qutrit & \(s_2/s_1\)\\
 \hline
 55&1.9&0.001528623913&\(3.94\times 10^{-12}\)&\(2.47\times 10^{-12}\)\\
 65&2.0&0.001528623897&\(1.93\times 10^{-13}\)&\(8.74\times 10^{-14}\)\\
 79&2.2&0.001528623898&\(7.45\times 10^{-15}\)&\(8.21\times 10^{-16}\)
\end{tabular}
\end{ruledtabular}
\end{table}

\subsection{One rotation cancels two phase signals}
Choose an even pulse on the right,
\begin{equation}
 a_1(s)=e^{-s^2/(2T^2)}\cos(4s),\qquad T=1/3 .
 \label{eq:pulse}
\end{equation}
On the left take two even packets and two odd packets in the order \((e_1,e_2,o_1,o_2)\). Here parity refers to time reflection. All four states are odd under field reversal.

Under \(t,s\mapsto-t,-s\), the two exponential weights in Eq.~\eqref{eq:m} exchange places. Hence \(m_e^-=m_e^+\) for an even packet and \(m_o^-=-m_o^+\) for an odd packet. Substitution gives
\begin{equation}
 \Xi=\begin{pmatrix}0&S_{eo}\\-S_{eo}^\tw&0\end{pmatrix},
 \quad (S_{eo})_{ab}=\frac{m_{e_a}^+m_{o_b}^+}{4\pi v}.
 \label{eq:eo}
\end{equation}
The block \(S_{eo}\) is an outer product, so its columns are parallel. For \(\Delta=1\) the eight frequencies in Appendix~\ref{app:cal} yield \(q=10^{-3}\), \(v=4.47463149\), and
\begin{equation}
 S_{eo}\simeq 10^{-3}
 \begin{pmatrix}
 1.06119749&-0.63943403\\
 -0.76690035&0.46210266
 \end{pmatrix}.
 \label{eq:block}
\end{equation}

Retain the two odd states and one even state \(\ket{e(\theta)}=\cos\theta\ket{e_1}+\sin\theta\ket{e_2}\). The signal for \(e(\theta)\) and \(o_b\) is proportional to the dot product of \((\cos\theta,\sin\theta)\) with column \(b\) of \(S_{eo}\). Choosing this vector perpendicular to the first column also makes it perpendicular to the second. Both signals vanish at the same angle,
\begin{align}
 \theta_*&=54.14532073^\circ,\nonumber\\
 \ket{e_*}&\simeq0.58573143\ket{e_1}+0.81050521\ket{e_2}.
 \label{eq:estar}
\end{align}
The qutrit is spanned by \(e_*,o_1,o_2\). The omitted state \(e_\perp=e(\theta_*-\pi/2)\) has couplings \(10^{-3}(1.30930,-0.78893)\) to the odd states. These are the only independent nonzero entries in Fig.~\ref{fig:protocol}(c).

Changing \(\theta\) preserves the matching conditions. At an offset \(\delta=\theta-\theta_*\), the eigenvalues of the compressed \(-i\Xi\) are \(0,\pm\sigma|\sin\delta|\). For fixed \(\delta\), Eq.~\eqref{eq:var} gives
\begin{equation}
 1-F_{\rm mix}(\delta)
 =\frac{\gamma^2 f(\ee)^2\sigma^2\sin^2\delta}{6(1-e^{-\ee})}
 +O(\gamma^3).
 \label{eq:offset}
\end{equation}
A one-degree offset restores \(1.745\%\) of the leading four-level leakage. For an offset of order \(\gamma\), the first-order response is as small as the first possible second-order correction to \(K\). At exact alignment the stronger bound in Eq.~\eqref{eq:fourth} applies.

\subsection{Three calculations of the response}\label{sec:checks}
We calculate \(\Xi\) in three ways. We integrate the moments in Eq.~\eqref{eq:m}, solve the driven clock equation, and integrate the ordered four-point function over four independent times. The last calculation retains the real and imaginary parts of all 16 matrix entries before projection. We subtract the scalar term in Eq.~\eqref{eq:thermal} analytically. Appendices~\ref{app:kernel} and \ref{app:check} give the kernels and the numerical procedures.

Figure~\ref{fig:angle}(a) shows the common zero of the two signals. As the grid is refined, the four-level norm converges to \(1.528623898\times10^{-3}\) and the qutrit norm falls to \(7.45\times10^{-15}\) [Fig.~\ref{fig:angle}(b) and Table~\ref{tab:check}]. The traceless real part has norm below \(6\times10^{-19}\) on the finest grid. The small qutrit residual measures numerical error in the first-order calculation. It places no bound on the second-order gap \(g_2\).

As a check away from the zero, we integrate the rotated packets again at \(\delta=-1^\circ\) and \(+1^\circ\). The two norms are \(2.6678165542\times10^{-5}\) and \(2.6678165557\times10^{-5}\), respectively. The moment formula gives \(2.6678165550\times10^{-5}\) at both offsets.

\subsection{A scalar of dimension three halves}\label{sec:second}
For \(\Delta=3/2\), the commutator on one boundary varies with temperature. Matching its derivative imposes an extra condition on each even--odd pair. We use nine frequencies to construct four new packets with \(q=0.085\). For the same right profile \(a_1\), the variance is now \(15.21928860\). The response block is
\begin{equation}
 S_{eo}\simeq10^{-2}
 \begin{pmatrix}
 1.67833629&-1.09508430\\
 -1.60206187&1.04531661
 \end{pmatrix}.
\end{equation}
We find \(\theta_*=46.33197696^\circ\) and \(\sigma=0.02770435229\). The driven and moment calculations agree within \(2.2\times10^{-13}\) in every entry. With 95 points per time in \([-2.35,2.35]\), the ordered integral gives a qutrit norm below \(6\times10^{-17}\). The cancellation persists for this second field dimension, although the angle and the size of the response change.

\section{Changing the pulse}\label{sec:many}
\subsection{Several strengths of the same pulse}
Equation~\eqref{eq:K} separates the pulse strength from the moments that select the code. If the strength is chosen at random and kept from the decoder, we must also check the products of different errors~\cite{Universal}.

Let \(A\) be fixed and let the pulse take finitely many distinct real strengths \(\lambda_a\) with fixed probabilities \(p_a>0\) summing to one. The corresponding Kraus operators are \(E_a=\sqrt{p_a}\exp(-i\lambda_a A)V_P\). Since the generator is the same for all pulses, each product involves only a difference of strengths. With \(M_{ab}=\Tr(E_a^\dagger E_b)/m\), the block Gram matrix satisfies
\begin{align}
 \mathcal G_{ab}&=E_a^\dagger E_b
 =\sqrt{p_a p_b}\,K_P(\lambda_b-\lambda_a)\nonumber\\
 &=M_{ab}\id_m+O(\gamma^2).
 \label{eq:multi}
\end{align}
The code thus meets the first-order correction condition for all pairs of errors.

At the saddle,
\begin{equation}
 M_{ab}=\sqrt{p_a p_b}\exp[-v(\lambda_a-\lambda_b)^2/2].
\end{equation}
This matrix is positive definite. Its quadratic form is a Gaussian average of the squared modulus of a linear combination of distinct exponentials. The average vanishes only if every coefficient is zero. For sufficiently small \(\gamma\), the smallest eigenvalue therefore stays positive and \(\sqrt{\mathcal G}=\sqrt M\otimes\id_m+O(\gamma^2)\).

Form the matrix with block columns \(E_a\). A decoder can undo its polar isometry and trace out the error label. The resulting logical Kraus operators are \(B_{ab}=(\sqrt{\mathcal G})_{ab}\)~\cite{Zheng}. Trace preservation and Eq.~\eqref{eq:input} give
\begin{align}
 1-F_e(\rho)&=\sum_{a,b}
 \big[\Tr(\rho B_{ab}^\dagger B_{ab})-|\Tr(\rho B_{ab})|^2\big]
 \nonumber\\
 &\leq\sum_{a,b}\|B_{ab}-(\sqrt M)_{ab}\id_m\|_2^2
 =O(\gamma^4).
 \label{eq:petz}
\end{align}
Each term in the first line is a variance, which is unchanged by subtracting a scalar from \(B_{ab}\). This proves the bound for every input to this fixed mixture. For \(\rho=\id_m/m\) the error is the sum of the squared Hilbert--Schmidt norms of the traceless parts of \(B_{ab}\), divided by \(m\). The bound can deteriorate if two strengths approach each other. A continuous distribution would require control of the small eigenvalues of the Gram operator.

\begin{figure*}[t]
\centering
\includegraphics[width=.97\textwidth]{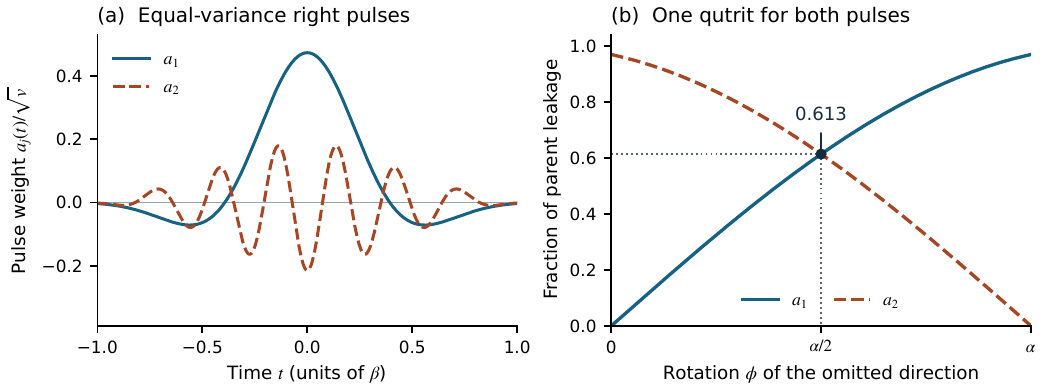}
\caption{Two pulse shapes on the same four states for \(\Delta=1\). (a) The pulses have the same variance \(v\) and satisfy the same matching conditions. (b) The omitted direction rotates through an angle \(\phi\) from the first plane toward the second. Each curve gives the remaining leakage divided by the four-level leakage for that pulse. At the crossing, both fractions equal \(0.61345\). The two unscaled signals differ in size, so the smallest absolute leakage occurs at a different angle. \AIplot}
\label{fig:two}
\end{figure*}

\subsection{One encoding for two pulse shapes}
Changing the shape of the pulse can rotate the plane \(\mathcal L\). Suppose the encoder must choose which direction to omit before learning which of two profiles \(a_1,a_2\) will be used. We compare two separate experiments with the same \(d\geq3\) input states. Each pulse meets the matching conditions. In experiment \(j\) the control selects either the identity or pulse \(j\) with equal probabilities. Each experiment may use its own decoder.

For the two nonzero responses \(\Xi_j\), write \(\sigma_j=\|\Xi_j\|_2\), \(\mathcal L_j=\ran_{\mathbb R}\Xi_j\), and \(H_j=-i\Xi_j/\sigma_j\). Each \(H_j\) has two nonzero eigenvalues, \(+1\) and \(-1\). A unit vector \(n\in\mathbb C^d\) specifies the code \(n^\perp\). Let \(R_j(n)\) be half the spectral width of the compression of \(H_j\) to this code. It is the fraction of the original leading leakage that remains for pulse \(j\),
\begin{equation}
 D_{E,j}^{\max}(n^\perp)=
 \gamma f(\ee_j)\sigma_j R_j(n)+O(\gamma^2).
 \label{eq:ratio}
\end{equation}

Let \(\alpha\) be the smallest angle between unit vectors in the two real planes. For real orthonormal basis matrices \(Q_1,Q_2\) of the planes, \(\cos\alpha=\|Q_1^\tw Q_2\|_2\). The smallest possible value of the larger residual fraction is
\begin{equation}
 \min_{\|n\|=1}\max\{R_1(n),R_2(n)\}=\sin(\alpha/2).
 \label{eq:trade}
\end{equation}
A common code of dimension \(d-1\) is therefore protected at first order exactly when the two planes share a nonzero direction.

To prove this result, let \(\Pi_j=H_j^2\) project onto the complex span of \(\mathcal L_j\). The compression has at most two nonzero eigenvalues. Taking the traces of the compression and its square gives their sum \(-n^\dagger H_jn\) and product \(-[1-\|\Pi_jn\|^2]\), with zeros included if the rank drops. The product is nonpositive, so the separation of these two eigenvalues gives the spectral width. Hence
\begin{equation}
 R_j(n)^2=1-\|\Pi_j n\|^2+\tfrac14(n^\dagger H_j n)^2.
 \label{eq:resid}
\end{equation}
The last term vanishes for real \(n\).

Set \(\theta_j=\arccos\|\Pi_j n\|\). The angle between the normalized projections of \(n\) is at least \(\alpha\), since the largest singular value of \(Q_1^\tw Q_2\) is unchanged over the complex numbers. The triangle inequality for the angle between rays gives \(\theta_1+\theta_2\geq\alpha\). This inequality also holds when a projection vanishes. By Eq.~\eqref{eq:resid}, \(R_j\geq\sin\theta_j\), so one of the two fractions must be at least \(\sin(\alpha/2)\). To reach this value, choose the closest pair of real unit vectors in the two planes and take their normalized sum as \(n\). Thus a real encoding attains the optimum even when complex encodings are allowed.

We can also compare the two signals with positive weights \(\omega_1,\omega_2\). Rotate \(n\) by \(\phi\) along the shortest arc between the closest real vectors. The residuals are \(\sin\phi\) and \(\sin(\alpha-\phi)\). The angle bound above shows that the optimum occurs when the weighted residuals are equal. Solving for their common value gives
\begin{equation}
 \min_n\max_j \omega_j R_j(n)=
 \frac{\omega_1\omega_2\sin\alpha}
 {\sqrt{\omega_1^2+\omega_2^2+2\omega_1\omega_2\cos\alpha}} .
 \label{eq:weighted}
\end{equation}
For absolute leakage use \(\omega_j=f(\ee_j)\sigma_j\) and multiply the result by \(\gamma\). For the leading worst-case infidelity, Eq.~\eqref{eq:wcvar} gives \(\omega_j=f(\ee_j)\sigma_j/(2\sqrt{1-e^{-\ee_j}})\). In that case square the result and multiply by \(\gamma^2\).

If a single channel applies the identity or either of the two pulses without revealing the choice, one must also test \(V_P^\dagger U_1^\dagger U_2V_P\). Failure of either binary test excludes first-order protection for this larger error set. Passing both leaves the mixed product to be checked.

\subsection{Two pulses that require different qutrits}
We keep the four \(\Delta=1\) states of Sec.~\ref{sec:packets}. To obtain \(a_2\), we project the cosine carrier at frequency 10 onto the null space of the six matching constraints and rescale it to the variance of \(a_1\) (Appendix~\ref{app:cal}). Figure~\ref{fig:two}(a) shows both pulses. Their response norms and smallest principal angle are
\begin{align}
 \sigma_1&=1.52862390\times10^{-3},\nonumber\\
 \sigma_2&=2.90607187\times10^{-5},\quad
 \alpha=75.67916^\circ .
 \label{eq:two}
\end{align}
The other principal angle is \(78.52170^\circ\). The qutrit in Eq.~\eqref{eq:estar} cancels the first signal but retains \(98.00\%\) of the second. At the best common angle, \(\phi=\alpha/2\), both fractions are \(0.61345\) [Fig.~\ref{fig:two}(b)].

To compare recovery errors at fixed nonzero strength, we use the worst-case fidelity \(F_{{\rm wc},j}\) for each pulse. Then Eq.~\eqref{eq:wcvar} gives
\begin{equation}
 \lim_{\gamma\to0}
 \frac{1-F_{{\rm wc},j}(P)}{1-F_{{\rm wc},j}(\id)}
 = R_j(n)^2,\qquad P=\id-nn^\dagger .
 \label{eq:lossratio}
\end{equation}
The best common encoding therefore retains \(37.63\%\) of each pulse's leading worst-case infidelity. The corresponding leakage fraction is \(61.35\%\). The two fractions are related by \(0.61345^2\simeq0.37632\).

The second pulse produces a much weaker signal on the full space. When the objective is to minimize the larger absolute leakage at equal \(\ee\), the best angle shifts to \(\phi=1.05035^\circ\). The resulting leakage is
\begin{equation}
 D_{\rm opt}=2.80212\times10^{-5}\gamma f(\ee)+O(\gamma^2).
 \label{eq:twoabs}
\end{equation}
Direct compression of the two response matrices confirms both optima.

\section{Discussion}\label{sec:discussion}
For the matched scalar packets, the response of the boundary clock selects which relative phases the control can detect. Matching removes the real state dependence of the exchange and the term linear in time in the clock commutator. The two exponentials in the remaining hyperbolic sine produce two moments of each packet. Omitting one direction in their span removes the entire first-order signal on the code.

The explicit examples illustrate both the protection and its limits. For each field dimension, a single rotation cancels two phase signals. The required angle depends on the wave packets. Changing only the pulse strength preserves the encoding, whereas two pulse shapes with the same variance can require different encodings. The angle between the two response planes quantifies this loss of protection.

Our calculation assumes the thermal disk, a free field on each fixed geometry, and the matching conditions in Eqs.~\eqref{eq:GH} and \eqref{eq:w}. Matter interactions, additional gravitational modes, or imperfect matching can introduce further terms in the response. The recovery also assumes access to both boundaries. Implementing it with restricted boundary operations remains an open problem.

At finite \(C\), a qutrit can be recovered exactly if the two middle eigenvalues of \(K\) coincide. Calculating \(B\) in Eq.~\eqref{eq:B} would establish whether they split at second order and determine the fourth-order contribution to the recovery error.

\begin{acknowledgments}
W.-Y.W. is supported in part by the National Science and Technology Council of Taiwan under Grants No.~\mbox{114-2112-M-033-011} and \mbox{115-2112-M-033-010}.
\end{acknowledgments}

\section*{Data availability}
The Supplemental Material~\cite{SM} contains the wave packet coefficients, numerical results, and Python programs for all figures, tables, and recovery tests. The programs use NumPy, SciPy, and Matplotlib.

\begingroup\interlinepenalty=10000
\section*{AI use disclosure}
OpenAI Codex (GPT-6) assisted with mathematical formulas, numerical implementation, figure code, and manuscript drafting. The author directed the revision and takes full responsibility for the content. Section~\ref{sec:checks} and Appendix~\ref{app:check} describe the numerical checks.

\par\endgroup
\appendix

\section{Constructing matched wave packets}\label{app:cal}
\subsection{Spectral weights}
Let \(x=\beta\omega>0\). We use the Fourier transform \(\widehat b(x)=\int dt\,b(t)e^{ixt}\). Each basis function is a Gaussian \(e^{-t^2/(2T^2)}\) of width \(T=1/3\) times a cosine or sine of frequency \(\nu\). Its transform at positive frequency is \(p_e\) for a cosine and \(ip_o\) for a sine, where
\begin{align}
 p_{e/o}(x,\nu)&=\frac{\sqrt{2\pi}T}{2}
 \big[e^{-T^2(x-\nu)^2/2}\nonumber\\
 &\hspace{20mm}{}\pm e^{-T^2(x+\nu)^2/2}\big].
 \label{eq:basis}
\end{align}
We use the upper sign for \(p_e\). The spectral weight for opposite boundaries is
\begin{align}
 m(x,r)&=\frac1\pi\int_{-\infty}^{\infty}dt\,
 e^{ixt}L_\Delta(t,0;r)\nonumber\\
 &=\frac{(2\pi/r)^{2\Delta-1}}{\pi\Gamma(2\Delta)}
 \left|\Gamma\!\left(\Delta+\frac{irx}{2\pi}\right)\right|^2 .
 \label{eq:mx}
\end{align}
The substitution \(y=e^{2\pi t/r}\) converts the Fourier integral to an Euler beta integral with arguments \(\Delta\pm irx/(2\pi)\). Shifting by half a thermal period gives the two frequency weights on a single boundary, proportional to \(e^{\pm rx/2}\). Their symmetric and antisymmetric combinations are
\begin{equation}
 g=m\cosh(rx/2),\qquad c=m\sinh(rx/2).
 \label{eq:gc}
\end{equation}
This spectral representation also specifies how we treat coincident points in smeared Wightman functions.

For packets of the same time parity, integrate the product of their real amplitudes against \(g\) to obtain the Gram matrix and against \(-\partial_r g\) to obtain the thermal slope. For an even--odd pair the corresponding entries are imaginary. Up to the sign fixed by the time orientation, their weights are \(c\) and \(-\partial_r c\). We set both integrals to zero.

For an even right pulse with spectral amplitude \(p_a\), the overlap and temperature constraints on an even left packet have weights \(m p_a\) and \(-(\partial_r m)p_a\). The delay constraint on an odd packet has weight \(x m p_a/(2\pi)\). We integrate over \(x>0\) and evaluate the weights and their derivatives at \(r=1\).

For \(\Delta=1\) the weights reduce to
\begin{equation}
 g=x\coth(rx/2),\quad c=x,\quad
 m=x/\sinh(rx/2).
 \label{eq:D1}
\end{equation}
Consequently \(-\partial_r g=m^2/2\), \(-\partial_r m=mg/2\), and \(\partial_r c=0\). For \(\Delta=3/2\), define \(R=(x^2+\pi^2/r^2)/2\). Then
\begin{equation}
 g=R,\quad c=R\tanh(rx/2),\quad
 m=R\sech(rx/2).
 \label{eq:D3}
\end{equation}
In this case
\begin{equation}
 -\partial_r c\big|_1=\pi^2\tanh(x/2)
 -R(x,1)(x/2)\sech^2(x/2).
 \label{eq:cslope}
\end{equation}
This derivative gives the extra constraint in Sec.~\ref{sec:second}. Omitting it can leave a dependence on the input in Eq.~\eqref{eq:thermal}. For the four-level examples we use adaptive integration over \([0,60]\) at \(\Delta=1\) and a 320-point Gauss--Legendre rule over \([0,80]\) at \(\Delta=3/2\).

\subsection{Choosing a common thermal slope}
For \(\Delta=1\) take eight frequencies \(\nu=1,4,\ldots,22\). For \(\Delta=3/2\) add the frequency 25. In each example the right pulse is a Gaussian times the cosine at frequency 4. We first construct the two even packets on the left. Let \(G_e,H_e\) be the matrices of the Gram and thermal forms on the even basis. Restrict both matrices to the null space of the two even constraints. Solve \(H_e b=\nu^{(H)}G_e b\) in that space. Normalize the eigenvectors in the Gram metric and choose the sign of each so that its largest component in absolute value is positive.

Choose a pair of eigenvectors with slopes \(\nu_l^{(H)}<q<\nu_h^{(H)}\). A packet with unit norm and slope \(q\) is
\begin{align}
 b&=\sqrt{1-\rho}\,b_l+\sqrt{\rho}\,b_h,\nonumber\\
 \rho&=(q-\nu_l^{(H)})/(\nu_h^{(H)}-\nu_l^{(H)}).
 \label{eq:mix}
\end{align}
Pair the smallest slope with the largest, then the second smallest with the second largest. The two resulting packets are orthogonal and have zero mutual thermal matrix element. To fix the basis used in the figures, multiply the two columns on the right by the rotation with columns \((0.8,0.6)^\tw\) and \((-0.6,0.8)^\tw\).

For the odd packets impose the delay condition and set the mixed Gram and slope entries with both even packets to zero. At \(\Delta=1\) the two mixed slope conditions hold automatically. Apply the same eigenvector construction and rotation in the remaining odd space. At \(\Delta=3/2\) its four slopes are approximately \(0.04935,0.06928,0.10215,0.69521\). Both pairs bracket \(q=0.085\).

At full precision, the largest absolute errors in \(G=\id\) and \(H=q\id\) are at most \(7.8\times10^{-15}\) and \(7.0\times10^{-17}\) for \(\Delta=1\). For \(\Delta=3/2\) they are below \(6\times10^{-14}\) and \(4\times10^{-15}\), respectively. To stay within the effective theory, the highest carrier frequency and the part of its spectrum with appreciable weight must lie below the ultraviolet cutoff.

\subsection{A second pulse for the same states}
To construct \(a_2\) in Fig.~\ref{fig:two}, keep the four left packets fixed. The new right profile has eight cosine coefficients. Collect the matching conditions in a matrix \(D\) with six rows. Each even packet gives an overlap row and a temperature row. Each odd packet gives one delay row.

Let the columns of \(N\) be a Euclidean orthonormal basis of \(\ker D\), and let \(u_{10}\) select the carrier at frequency 10. Project to obtain \(z=NN^\tw u_{10}\). The coefficient vector \(\sqrt{v/(z^\tw G_e z)}\,z\) gives the original variance \(v\). All six residuals are below \(10^{-14}\). The numerical supplement gives the full coefficients.

\section{Ordered four-point function}\label{app:kernel}
\subsection{Continuation to real time}
After removing the modes \(0,\pm1\), the Euclidean propagator from Eq.~\eqref{eq:I2} is \(\gamma g_E(z)/(4\pi^2)\) in the strip \(0<\Re z<2\pi\), where~\cite{MSY}
\begin{align}
 g_E(z)&=-\tfrac12(z-\pi)^2+(z-\pi)\sin z\nonumber\\
 &\quad+1+\pi^2/6+\tfrac52\cos z.
 \label{eq:prop}
\end{align}
The two limits of this function obey
\begin{equation}
 g_E(0^++ix)-g_E(2\pi^-+ix)=2\pi i(x-\sinh x).
 \label{eq:jump}
\end{equation}
Converting the two angular displacements to Lorentzian variables multiplies this difference by \((-i)^2\). This gives the sign of the commutator in Eq.~\eqref{eq:comm}.

To first order a clock fluctuation multiplies the two-point function at endpoints \(i,j\) by \(1+\Delta\mathcal B_{ij}\), with
\begin{equation}
 \mathcal B_{ij}=\epsilon_i'+\epsilon_j'
 -(\epsilon_i-\epsilon_j)\cot[(z_i-z_j)/2],
 \label{eq:bilocal}
\end{equation}
Here \(\epsilon_i=\epsilon(z_i)\). The three redundant modes drop out of this combination. Contracting two such vertices with Eq.~\eqref{eq:prop} gives the exchange between two pairs of endpoints.

\subsection{Crossed and nested pairings}
Let \(z_1=\pi+ia,\ z_2=\pi+ib,\ z_3=ic,\ z_4=id\). Here \(a,b,c,d\) denote real angular times. We add infinitesimal real shifts that preserve the indicated operator order. For the crossed pairing \((13)(24)\), define \(x=a-c,\ y=b-d\) and use the functions \(p,u\) from Sec.~\ref{sec:rank}. Contracting the two vertices gives the dimensionless kernel
\begin{align}
 \mathcal X={}&[p(x)-i\pi u(x)][p(y)-i\pi u(y)]\nonumber\\
 &+2\pi\{[\pi-i(c-b)]u(x)u(y)-i S\},\nonumber\\
 S={}&\frac{\sinh[(x+y)/2]+\sinh[(a+c-b-d)/2]}
 {\cosh(x/2)\cosh(y/2)} .
 \label{eq:cross}
\end{align}
For the nested pairing \((14)(23)\), set \(x'=a-d,\ y'=b-c\). Continuing the outer pair cyclically gives
\begin{equation}
 \mathcal Y=[p(x')+i\pi u(x')][p(y')-i\pi u(y')].
 \label{eq:nested}
\end{equation}
Taking the real part of either expression gives Eq.~\eqref{eq:real} in its own time differences. The imaginary part of \(\mathcal Y\) is a sum of products of \(p\) and \(u\) and hence vanishes after matching.

To see which term produces the commutator, repeat each contraction with the left endpoints exchanged. The term containing \(g_E(z_3-z_4)\) and the four propagators between opposite boundaries are the same in both orders. The propagator between the left endpoints changes from \(g_E(z_1-z_2)\) to \(g_E(z_1-z_2+2\pi)\). Integrating the endpoint derivatives by parts at 1 and 2 gives the sources in Eq.~\eqref{eq:source}. The difference of the two propagators then gives Eq.~\eqref{eq:pair}.

\section{Numerical checks}\label{app:check}
\subsection{Direct integration}
We set \((a,b,c,d)=2\pi(t,t',s,s')\) in Appendix~\ref{app:kernel}. Write \(L_{13}=L_\Delta(t,s)\), with the other pairs defined in the same way. The mixed part of the ordered integral at leading order is
\begin{align}
 \frac{Q^{\rm mixed}_{ij}}{2v\gamma}
 &=\frac{\Delta^2}{8\pi^2 v}\int dt\,dt'\,ds\,ds'\,
 b_i(t)b_j(t')a(s)a(s')\nonumber\\
 &\quad\times
 (L_{13}L_{24}\mathcal X+L_{14}L_{23}\mathcal Y).
 \label{eq:quad}
\end{align}
In the integral, \(a(s)\) denotes the right pulse of Eq.~\eqref{eq:ops}. Equations~\eqref{eq:K} and \eqref{eq:weak} predict \(i\Xi\) for this normalized matrix. We use the trapezoidal rule in each of the four time variables. We take the Hermitian part before calculating the norms. At \(\Delta=3/2\) and 95 points per time, the deviation from Hermiticity before this step is below \(3\times10^{-17}\). As a separate check, we contract the vertices in Eq.~\eqref{eq:bilocal} directly at 24 sets of times. Both kernels agree with these contractions to within \(3\times10^{-14}\).

\subsection{Driven clock and a separate two-state test}
For each source we solve
\begin{equation}
 (\partial_x^4-\partial_x^2)X_i(x)=\frac{1}{2\pi}J_i(x/2\pi)
 \label{eq:ode}
\end{equation}
with \(X_i\) and its first three derivatives set to zero at the initial grid point. Antisymmetrizing the retarded solution in the two sources recovers Eq.~\eqref{eq:causal},
\begin{equation}
 \Xi_{ij}=\frac{1}{4\pi v}\int dt\,
 [J_i(t)X_j(2\pi t)-J_j(t)X_i(2\pi t)] .
 \label{eq:driven}
\end{equation}
We interpolate the sources with quintic splines, solve the equation with an eighth-order Dormand--Prince integrator, and use Simpson's rule for the final integral. The moment method evaluates Eq.~\eqref{eq:m} directly.

As a separate test we use two \(\Delta=1\) states made from the five frequencies \(1,4,7,10,13\), with \(q\simeq0.05256563\). We vary the width of the right pulse while keeping the left states fixed. At each width we adjust the right coefficients to satisfy the matching conditions and restore the original variance. We also test a pulse with zero odd moment at width \(T\). Table~\ref{tab:ref} compares the three methods.

\begin{table}[t]
\caption{Signed response \(\Xi_{eo}\) for the two-state test. The ordered integral uses 65 points per time. In the last row we impose \(m_o^+=0\) at the original width, so the predicted response vanishes.}
\label{tab:ref}
\begin{ruledtabular}
\begin{tabular}{lrrr}
 Right width & Driven & Ordered & Moments\\ \hline
 \(0.9T\)&0.07082392426&0.07082392425&0.07082392425\\
 \(T\)&0.07961461702&0.07961461702&0.07961461702\\
 \(1.1T\)&0.08527263383&0.08527263376&0.08527263383\\
 Null, \(T\)&\(-1.27\times10^{-14}\)&\(-1.51\times10^{-13}\)&\(-1.59\times10^{-18}\)
\end{tabular}
\end{ruledtabular}
\end{table}

For the reference pulse, increasing the number of grid points in the driven calculation from 301 to 601 and then to 1001 gives \(0.0796146170090\), \(0.0796146170240\), and \(0.0796146170250\).

\subsection{Pulse strength and recovery}
For a standard normal variable \(Z\), differentiating the characteristic function twice gives
\begin{equation}
 -\mathbb E[(Z^2-1)\cos(\sqrt{\ee}\,Z)]
 =\ee e^{-\ee/2}=f(\ee).
 \label{eq:gauss}
\end{equation}
This expression includes the weak-pulse factor \(\ee\) multiplying the sum in Eq.~\eqref{eq:resum}. A 64-point Gaussian quadrature gives agreement within \(3\times10^{-16}\) at \(\ee=0.02,0.25,1,2,4\).

For the example spectrum in Sec.~\ref{sec:finite}, we maximize the mixed-input fidelity numerically over the three intervals in Eq.~\eqref{eq:interlace}. We also test the decoder on 128 channels, with 32 examples at each input dimension \(2,3,4,6\). We draw the eigenvalues of \(K\) uniformly from \([-0.995,0.995]\) and choose a random orthonormal eigenbasis. The isometry \(V\psi=(\psi,0)\) realizes the overlap \(V^\dagger U V=K\) with the unitary
\begin{equation}
 U=\begin{pmatrix}
 K&\sqrt{\id-K^2}\\
 \sqrt{\id-K^2}&-K
 \end{pmatrix}.
\end{equation}
We obtain each polar factor by singular value decomposition. We then form the recovered Kraus operators and minimize Eq.~\eqref{eq:input} over nonnegative eigenstate probabilities that sum to one. The largest difference from Eq.~\eqref{eq:wc} is \(5.11\times10^{-15}\). Coherent inputs provide a separate check of Eq.~\eqref{eq:arc}. These channel tests are independent of the gravitational calculation. They give no estimate of the second-order matrix \(B\).

\end{document}